\documentclass[preprint,comments,norevision]{ptephy_om}
\preprintnumber{RIKEN-iTHEMS-Report-26}
\revisionnum{4}

\usepackage{booktabs}

\usepackage{hyperref}
\usepackage{orcidlink}

\newtheorem{theorem}{Theorem}[section]
\newtheorem{lemma}[theorem]{Lemma}
\newtheorem{proposition}[theorem]{Proposition}
\newtheorem{corollary}[theorem]{Corollary}
\newtheorem{conjecture}[theorem]{Conjecture}

\newcommand{\calD}{\mathcal{D}}
\newcommand{\calT}{\mathcal{T}}
\newcommand{\Stokes}{\mathsf{S}}
\newcommand{\one}{\mathbf{1}}

\title{Resurgence of Itzykson--Zuber integrals beyond the unitary group:
Stokes constants from Dunkl kernels}

\author{Okuto Morikawa \orcidlink{0000-0002-0044-4491}}
\affil{Center for Interdisciplinary Theoretical and Mathematical Sciences (iTHEMS),
RIKEN, Wako 351-0198, Japan
\email{okuto.morikawa@riken.jp}
}

\begin{document}
\begin{abstract}
The Harish-Chandra--Itzykson--Zuber (HCIZ) integral over the unitary group
is one-loop exact: the large-coupling expansion around each permutation
saddle terminates.
In this paper, on the basis of the type-$A$ Dunkl kernel with
multiplicity~$k$, we study the one-parameter family of $\beta$-deformed HCIZ
integrals ($k=\beta/2$), which contains the orthogonal, unitary, and
symplectic cases at $k=1/2$, $1$, and~$2$.
The vector of non-symmetric kernels obeys a linear differential equation
whose formal solutions are labeled by permutations, and their Borel
transforms satisfy a Fuchsian system of Okubo type.
Then, for real spectra, we conjecture that the first singularity of the
Borel transform on each real ray appears at the nearest action difference
to a saddle related by a transposition, with the Stokes constant
$2\rmi\sin\pi k$; this is proven for $N=2$ and is checked numerically for
$N=3$ and~$4$.
Singularities farther away are reached by lateral continuation, and they
include those of non-adjacent saddles, with coefficients that are
polynomials in $2\rmi\sin\pi k$; for $N=3$, we derive them from a
hypergeometric representation of the Borel transform.
At positive integer~$k$, we prove that the per-saddle series terminate and
that the tail of their $k$-derivative, beyond the order $kM$, is exactly
given by the terminating series of the adjacent saddles; this is a Cheshire cat realization of the one-loop
exactness.
\end{abstract}
\maketitle

\section{Introduction}
\label{sec:intro}

The semiclassical expansion of a group integral is exact only in special
cases: the Harish-Chandra--Itzykson--Zuber (HCIZ)
integral~\cite{Harish-Chandra:1957dhy,Itzykson:1979fi}
\begin{equation}
  \vsub{I}{U(N)}(X,Y)
  =\int_{\mathrm{U}(N)}\rmd U\,\rme^{\tr XUYU^\dagger}
  =\prod_{p=1}^{N-1}p!\,
  \frac{\det\bigl[\rme^{x_iy_j}\bigr]_{i,j=1}^N}{\Delta(x)\Delta(y)},
  \label{eq:HCIZ}
\end{equation}
where $x$ and~$y$ are the eigenvalues of the Hermitian matrices $X$ and~$Y$
and $\Delta$ is the Vandermonde determinant, is the standard example.
The saddle points of the exponent are the $N!$ permutation matrices, and
each of them contributes $\rme^{\sum_ix_iy_{\sigma(i)}}$ times a one-loop
determinant without higher-order corrections; this is nothing but the
Duistermaat--Heckman (DH) theorem~\cite{Duistermaat:1982vw}.
From the viewpoint of resurgence~\cite{Ecalle:1981,Dorigoni:2014hea,Aniceto:2018bis},
a natural question is what happens when the one-loop exactness is lost.

Let us consider the integral over the orthogonal group,
\begin{equation}
  \vsub{I}{O(N)}(X,Y)=\int_{\mathrm{O}(N)}\rmd O\,\rme^{\tr XOYO^{\mathsf{T}}},
  \label{eq:OHCIZ}
\end{equation}
where $X$ and~$Y$ are real symmetric matrices.
This integral appears in real Wishart ensembles~\cite{James:1964,Muirhead:1982},
and no determinantal formula is known for it.
The saddle points are again permutations (up to signs), but the expansion
in~$1/t$ around each of them, with $t$ an overall coupling, does not
terminate.
These two integrals belong to a one-parameter family: the $\beta$-deformed
HCIZ integral is the multivariate Bessel function, which is the
symmetrization of the type-$A$ Dunkl kernel $K_k(x,y)$ with multiplicity
$k=\beta/2$~\cite{Dunkl:1989dvp,Dunkl:1991,Opdam:1993,deJeu:1993,Baker:1996kq,Rosler:2003}.
The orthogonal, unitary, and symplectic integrals correspond to $k=1/2$, $1$,
and~$2$, respectively.
The WKB expansion of the scalar integral for arbitrary~$\beta$ was studied
by Hikami and Br\'ezin~\cite{Hikami:2006wya}.

Recently, the non-symmetric kernel has been used in matrix
models: Drachov and Morozov showed that every correlator
$\braket{U_{i_1j_1}\cdots\bar{U}_{i_nj_n}}$ in the Itzykson--Zuber measure is
linear in $K_1(x,\sigma y)$ with $\sigma\in S_N$~\cite{Drachov:2026bwq}.
For instance, the pair correlator is a partial symmetrization,
$\braket{|U_{ij}|^2}\vsub{I}{U(N)}=\frac{1}{N!}\sum_{\sigma(i)=j}K_1(x,\sigma y)$;
see Refs.~\cite{Eynard:2005wg,Bergere:2008da} and references therein.

In this paper, we regard $k$ as a parameter of resurgence and study the
full vector of non-symmetric kernels, not only its symmetrization.
Our results are as follows:
(i) The vector $\bigl(K_k(tx,\sigma y)\bigr)_{\sigma\in S_N}$ obeys a linear
differential equation of rank~$N!$ with an irregular singularity at
$t=\infty$, whose formal solutions are labeled by saddles; their Borel
transforms obey a Fuchsian system of Okubo type.
(ii) For real spectra, we conjecture that the first singularity of the
Borel transform on each real ray appears at the nearest action difference
to a saddle related by a transposition, and that the Stokes constant is
\begin{equation}
  \Stokes_k=2\rmi\sin\pi k,
  \label{eq:mainresult}
\end{equation}
which does not depend on $N$, $x$, $y$, or the saddle.
This is proven for $N=2$ and is checked numerically for $N=3$ and~$4$.
(iii) Farther singularities, reached by lateral continuation, include
those of non-adjacent saddles; for instance, a three-cycle appears with the
coefficient~$\Stokes_k^2$.
For $N=3$, all these data follow from a hypergeometric representation of
the Borel transform (Proposition~\ref{prop:N3}).
(iv) At positive integer~$k$, the per-saddle series terminate, and their
$k$-derivative at orders higher than $kM$ is exactly given by the terminating series of the adjacent
saddles (Theorem~\ref{thm:cheshire}).
The DH localization of the unitary integral appears as the Cheshire
cat limit~\cite{Kozcaz:2016wvy} of a resurgent structure, which is fully
visible at the orthogonal point $k=1/2$.

\section{Dunkl kernel and saddle-point equation}
\label{sec:ode}

Let $s_{ij}$ act on functions of $x\in\bbR^N$ by exchanging $x_i$
and~$x_j$.
The type-$A$ Dunkl operators~\cite{Dunkl:1989dvp},
\begin{equation}
  \calD_i=\frac{\partial}{\partial x_i}
  +k\sum_{j\neq i}\frac{1-s_{ij}}{x_i-x_j},
  \qquad
  \text{$i=1$, \dots, $N$},
\end{equation}
commute with each other, and the Dunkl kernel $K_k(x,y)$ is the unique
solution of $\calD_iK_k(x,y)=y_iK_k(x,y)$ with $K_k(0,y)=1$ that is
analytic in~$x$~\cite{Dunkl:1991,Opdam:1993}.
Note that $K_k(wx,wy)=K_k(x,y)$ for $w\in S_N$.
The symmetrization
\begin{equation}
  J_k(x,y)=\frac{1}{N!}\sum_{\sigma\in S_N}K_k(x,\sigma y),
  \qquad
  (\sigma y)_i=y_{\sigma(i)},
\end{equation}
is the $\beta$-deformed HCIZ integral with $\beta=2k$; in particular,
$J_{1/2}=\vsub{I}{O(N)}$ and
$J_1=\vsub{I}{U(N)}$~\cite{Opdam:1993,Baker:1996kq,Rosler:2003}.\footnote{%
The integral~\eqref{eq:OHCIZ} is the real-symmetric ($\beta=1$) one, not the integral over the Lie algebra $\mathfrak{so}(N)$ in Ref.~\cite{Ferrer:2006fd}, which is DH exact.}

We consider the $N!$ functions $\Phi_\sigma(t)=K_k(tx,\sigma y)$ for fixed
generic $x$ and~$y$, together with the actions
$S_\sigma=\sum_ix_iy_{\sigma(i)}$.
The Euler operator built from the Dunkl operators is
$\sum_ix_i\calD_i=x\cdot\partial_x+k\sum_{i<j}(1-s_{ij})$.
Acting with it on $K_k(x,\sigma y)$ and using
$s_{ij}K_k(x,\sigma y)=K_k(x,\sigma\tau_{ij}y)$ with the transposition
$\tau_{ij}=(ij)$, we obtain for $Y_\sigma(t)=t^{kM}\Phi_\sigma(t)$ with
$M=N(N-1)/2$:
\begin{equation}
  \frac{\rmd Y}{\rmd t}=\Bigl(S+\frac{k}{t}\,T\Bigr)Y,
  \qquad
  S=\diag(S_\sigma),
  \qquad
  T_{\sigma\rho}=
  \begin{cases}
    1 & \text{if $\sigma^{-1}\rho$ is a transposition},\\
    0 & \text{otherwise}.
  \end{cases}
  \label{eq:ode}
\end{equation}
Here, $T$ is the adjacency matrix of the Cayley graph of~$S_N$ generated
by all transpositions.
Equation~\eqref{eq:ode} has a regular singularity at $t=0$ and an
irregular singularity of Poincar\'e rank one at $t=\infty$.
For generic $x$ and~$y$, the actions $S_\sigma$ are distinct, and there is
one formal solution for each saddle:
\begin{equation}
  \widehat{Y}^{(\sigma)}(t)
  =\rme^{tS_\sigma}\sum_{n=0}^\infty h^{(\sigma)}_n\,t^{-n},
  \qquad
  h_0^{(\sigma)}=e_\sigma,
  \label{eq:formal}
\end{equation}
where $h_n^{(\sigma)}\in\bbC^{N!}$ and $e_\sigma$ is the unit vector.
With $A^{(\sigma)}_\rho=S_\sigma-S_\rho$ and
$A^{(\sigma)}=\diag(A^{(\sigma)}_\rho)$, Eq.~\eqref{eq:ode} gives the
recursion
\begin{equation}
  A^{(\sigma)}h^{(\sigma)}_n=(n-1)\,h^{(\sigma)}_{n-1}+k\,T\,h^{(\sigma)}_{n-1},
  \qquad
  n\geq1.
  \label{eq:recursion}
\end{equation}
The $\rho=\sigma$ component of Eq.~\eqref{eq:recursion} at order $n+1$
fixes $h^{(\sigma)}_{n,\sigma}=-(k/n)(Th^{(\sigma)}_n)_\sigma$, and the
other components determine $h^{(\sigma)}_{n,\rho}$.
The expansion of $J_k(tx,y)$ around the saddle~$\sigma$ is
$t^{-kM}\rme^{tS_\sigma}\sum_nt^{-n}\sum_\rho h^{(\sigma)}_{n,\rho}$ up to a
constant, and those of the correlators in Ref.~\cite{Drachov:2026bwq} are
partial sums over~$\rho$.

For non-integer~$k$, the coefficients grow as $(n-1)!$, whereas for
positive integer~$k$ we find $h^{(\sigma)}_n=0$ for all $n>kM$; the latter
is proven in Theorem~\ref{thm:cheshire} below.
At $k=1$, the sum $\sum_\rho h^{(\sigma)}_{n,\rho}$ vanishes for all
$n\geq1$, which reproduces the DH exactness of Eq.~\eqref{eq:HCIZ}; the
individual components, which enter the correlators, terminate at
order~$M$.
The termination at integer~$k$ is consistent with the quasi-exponential
(Baker--Akhiezer) form of the Calogero--Moser eigenfunctions at integer
coupling~\cite{Chalykh:1990}.
The orthogonal integral at $k=1/2$ is, therefore, the simplest group
integral of this type whose saddle-point expansion is divergent.

\section{Borel plane and Stokes constants}
\label{sec:borel}

We define the Borel transform
$\widehat{H}^{(\sigma)}(\zeta)=\sum_{n\geq0}h^{(\sigma)}_n\zeta^n/n!$, so that
the Borel sum along a direction~$\theta$ is
\begin{equation}
  \widehat{Y}^{(\sigma)}_\theta(t)
  =\rme^{tS_\sigma}\biggl[e_\sigma
  +\int_0^{\rme^{\rmi\theta}\infty}\rmd\zeta\,\rme^{-t\zeta}\,
  \frac{\rmd\widehat{H}^{(\sigma)}}{\rmd\zeta}\biggr].
  \notag
\end{equation}
Multiplying Eq.~\eqref{eq:recursion} by $\zeta^{n-1}/(n-1)!$ and summing
over~$n$, we have
\begin{equation}
  \bigl(A^{(\sigma)}-\zeta\bigr)\frac{\rmd\widehat{H}^{(\sigma)}}{\rmd\zeta}
  =k\,T\,\widehat{H}^{(\sigma)}(\zeta),
  \qquad
  \widehat{H}^{(\sigma)}(0)=e_\sigma.
  \label{eq:okubo}
\end{equation}
This is a Fuchsian system of Okubo type with simple poles at
$\zeta=A^{(\sigma)}_\rho$ for $\rho\in S_N$ and at infinity.
The residue at $\zeta=A^{(\sigma)}_\rho$ is the rank-one matrix
$-k\,e_\rho\,e_\rho^{\mathsf{T}}T$, which is nilpotent because
$T_{\rho\rho}=0$.
Thus, along a given continuation path~$\gamma$, the Borel transform has the
local form
\begin{equation}
  \widehat{H}^{(\sigma)}(\zeta)
  =\text{(holomorphic)}
  +c^{\gamma}_{\rho\sigma}(k)\,
  \widehat{H}^{(\rho)}(\zeta-A^{(\sigma)}_\rho)\log(\zeta-A^{(\sigma)}_\rho)
  \label{eq:local}
\end{equation}
near $\zeta=A^{(\sigma)}_\rho$, where the coefficient is given by
$c^{\gamma}_{\rho\sigma}(k)=-k\,(T\widehat{H}^{(\sigma)})_\rho$ evaluated at
$\zeta=A^{(\sigma)}_\rho$.
We write $\Stokes^{\gamma}_{\rho\sigma}=-2\pi\rmi\,c^{\gamma}_{\rho\sigma}$,
which is the Stokes constant in the normalization of
Eq.~\eqref{eq:largeorder} below.

\subsection{Nearest singularities}
\label{sec:nearest}

Note that a pole of Eq.~\eqref{eq:okubo} is not necessarily a singularity
of the column $\widehat{H}^{(\sigma)}$, since $c^{\gamma}_{\rho\sigma}$ may
vanish.
For a direction from the origin, we call the singularity of
$\widehat{H}^{(\sigma)}$ closest to the origin the first singularity in
this direction.
Then, the standard dispersive argument~\cite{Aniceto:2018bis} relates the
first singularities to the large-order behavior of $h^{(\sigma)}_n$.
Our claim is summarized as follows:
\begin{conjecture}
\label{conj:stokes}
Let $\calT$ be the set of the $M$ transpositions, let $k>0$ be non-integer,
and let $x$ and~$y$ be real and generic.
On each real ray from the origin, the first singularity of
$\widehat{H}^{(\sigma)}$ is at $A^{(\sigma)}_{\sigma\tau}$ with
$\tau\in\calT$ of the smallest modulus on this ray, and
$\Stokes_{\sigma\tau\,\sigma}=\Stokes_k=2\rmi\sin\pi k$; the poles of
Eq.~\eqref{eq:okubo} before it are removable for this column.
If the ray contains no $A^{(\sigma)}_{\sigma\tau}$, the column has no
singularity on it.
Consequently,
\begin{equation}
  h^{(\sigma)}_n\simeq\frac{\Stokes_k}{2\pi\rmi}
  \sum_{\tau\in\calT_{\min}}\sum_{m\geq0}
  \frac{\Gamma(n-m)}{\bigl(A^{(\sigma)}_{\sigma\tau}\bigr)^{n-m}}\,
  h^{(\sigma\tau)}_m
  \label{eq:largeorder}
\end{equation}
as $n\to\infty$, where $\calT_{\min}$ is the set of $\tau\in\calT$ that
attain the smallest $|A^{(\sigma)}_{\sigma\tau}|$, and the sum over~$m$ is
understood as an asymptotic expansion in~$1/n$, up to corrections that are
exponentially small in~$n$.
\end{conjecture}
For example, for $N=3$ with the data of Table~\ref{tab:largeorder} and
$\sigma=(2,3,1)$, the pole at $A=-1$ of the three-cycle $(3,1,2)$ is
removable, and the first singularity on the negative real axis is at
$A=-4$ of the transposition $(2,1,3)$.
The restriction to real spectra is essential: for complex $x$ and~$y$, we
find that a three-cycle can give a singularity with the coefficient
$\Stokes_k^2$ at the end of a segment that contains no other pole.

\begin{proposition}
\label{prop:N2}
Conjecture~\ref{conj:stokes} holds for $N=2$.
\end{proposition}
\begin{proof}
For $N=2$, we set $\bar{S}=(S_{\mathrm{id}}+S_{(12)})/2$ and
$a=(S_{\mathrm{id}}-S_{(12)})/2$.
One can check directly that
\begin{equation}
  \begin{pmatrix}Y_{\mathrm{id}}\\Y_{(12)}\end{pmatrix}
  \propto\rme^{t\bar{S}}\sqrt{t}
  \begin{pmatrix}
    I_{k-1/2}(at)+I_{k+1/2}(at)\\
    I_{k-1/2}(at)-I_{k+1/2}(at)
  \end{pmatrix}
\end{equation}
solves Eq.~\eqref{eq:ode}.
In the Borel plane, with $z=\zeta/A^{(\mathrm{id})}_{(12)}$, the two
components of $\widehat{H}^{(\mathrm{id})}$ are
${}_2F_1(k,-k;1;z)$ and $kz\,{}_2F_1(1+k,1-k;2;z)$.
The Gauss summation formula gives
$c_{(12)\,\mathrm{id}}=-k\,{}_2F_1(k,-k;1;1)=-\sin\pi k/\pi$, that is,
$\Stokes_{(12)\,\mathrm{id}}=2\rmi\sin\pi k$; this is consistent with the
Stokes multiplier $2\rmi\cos\pi\nu$ of $I_\nu(z)$ at $\nu=k\mp1/2$~\cite{DLMF}.
\end{proof}
For $k=1/2$, the Bessel functions reduce to $I_0$ and~$I_1$, and the above
is nothing but the classical Stokes phenomenon of the $\mathrm{O}(2)$
integral $\int\rmd\theta\,\rme^{h\cos2\theta}$.

For Table~\ref{tab:largeorder}, we generated $h^{(\sigma)}_n$ up to $n=60$
and $n=40$ for $N=3$ and~$4$, respectively, in exact rational arithmetic from
Eq.~\eqref{eq:recursion}, and compared it with the right-hand side of
Eq.~\eqref{eq:largeorder} truncated at $m\leq6$.
Representative results are listed in Table~\ref{tab:largeorder}.
The relative errors decrease with~$n$, as expected for an asymptotic
expansion, and are insensitive to~$k$.
In particular, they remain at the same level for the saddles~$\sigma$
whose nearest candidate for a Borel singularity is a non-adjacent saddle
(e.g., $|A|=1$ to be compared with $2$ for $N=3$, and $|A|=2$ to be
compared with $10$ for $N=4$); if $\widehat{H}^{(\sigma)}$ had a nearest
singularity there, it would dominate $h_n^{(\sigma)}$ exponentially in~$n$.
For $N=4$ and $\sigma=\mathrm{id}$, the two smallest transposition gaps are
$5$ and~$6$, and the error at $n=40$ is nothing but the omitted term of
relative size $(5/6)^{40}\simeq6.8\times10^{-4}$; at $n=100$, it is
$1.3\times10^{-8}$.
We also find that Eq.~\eqref{eq:largeorder} holds for each component of
$h^{(\sigma)}_n$, and hence for $J_k$ and for any partial symmetrization.
Note, however, that these large-order tests are sensitive only to the
nearest singularities.

\begin{table}[t]
  \centering
  \caption{Relative error of the large-order relation~\eqref{eq:largeorder}
  for the $\sigma$-component of $h^{(\sigma)}_n$, with the sum over~$m$
  truncated at $m\leq6$.
  The last two columns give the smallest $|A^{(\sigma)}_\rho|$ among the
  adjacent ($\rho=\sigma\tau$) and the non-adjacent saddles.
  We use $x=(0,2,3)$ and $y=(0,3,4)$ for $N=3$, and $x=(0,2,3,7)$ and
  $y=(0,3,8,61)$ for $N=4$.
  The saddle~$\sigma$ is written as $(\sigma(1),\dots,\sigma(N))$.}
  \label{tab:largeorder}
  \begin{tabular}{cccccc}
    \toprule
    $N$ & $k$ & $\sigma$ & Rel.\ error (at $n$) & Adjacent $|A|_{\min}$ & Non-adjacent $|A|_{\min}$\\
    \midrule
    2 & $1/2$ & $(1,2)$ & $1.5\times10^{-8}$ ($60$) & $1$ & --- \\
    3 & $1/2$ & $(1,2,3)$ & $1.5\times10^{-8}$ ($60$) & $1$ & $9$ \\
    3 & $1/2$ & $(2,3,1)$ & $4.5\times10^{-8}$ ($50$) & $2$ & $1$ \\
    3 & $1/3$ & $(1,2,3)$ & $1.9\times10^{-8}$ ($60$) & $1$ & $9$ \\
    3 & $1/4$ & $(2,3,1)$ & $2.0\times10^{-8}$ ($60$) & $2$ & $1$ \\
    3 & $7/10$ & $(2,3,1)$ & $8.1\times10^{-9}$ ($60$) & $2$ & $1$ \\
    3 & $3/2$ & $(2,3,1)$ & $4.7\times10^{-9}$ ($60$) & $2$ & $1$ \\
    4 & $1/2$ & $(1,2,3,4)$ & $6.8\times10^{-4}$ ($40$) & $5$ & $14$ \\
    4 & $1/2$ & $(2,4,3,1)$ & $1.6\times10^{-6}$ ($40$) & $15$ & $3$ \\
    4 & $1/2$ & $(3,2,4,1)$ & $3.0\times10^{-7}$ ($40$) & $10$ & $2$ \\
    \bottomrule
  \end{tabular}
\end{table}

\subsection{Lateral continuation and non-adjacent saddles}
\label{sec:lateral}

When real $x$ and~$y$ are taken, all the $A^{(\sigma)}_\rho$ are real, and a
singularity behind another one on the same ray can be reached only by
lateral continuation, that is, along a path~$\gamma_\pm$ that avoids the
preceding poles from above or below.
Contrary to the naive extension of Conjecture~\ref{conj:stokes}, such
singularities include those of non-adjacent saddles.

For $N=3$, the scalar projection is given in closed form:
\begin{proposition}
\label{prop:N3}
For $N=3$,
\begin{equation}
  \one^{\mathsf{T}}\widehat{H}^{(\sigma)}(\zeta)
  ={}_2F_1\bigl(k,1-k;1;z(\zeta)\bigr),
  \qquad
  z(\zeta)=1-\prod_{\tau\in\calT}
  \Bigl(1-\frac{\zeta}{A^{(\sigma)}_{\sigma\tau}}\Bigr).
  \label{eq:N3}
\end{equation}
Here, $\one$ denotes the $N!$-component column vector whose entries are all unity.
\end{proposition}
\begin{proof}
Let $E$ and~$O$ be the sums of the components of
$\widehat{H}^{(\sigma)}$ with even and odd $\sigma^{-1}\rho$, respectively,
and let $P$ and~$Q$ be the monic cubic polynomials whose roots are the
corresponding action differences.
For $N=3$, an even and an odd permutation are always related by a
transposition, so that Eq.~\eqref{eq:okubo} gives
$E'=-k(P'/P)O$ and $O'=-k(Q'/Q)E$.
Since $\sum_\rho\sgn(\rho)\,\rme^{tS_\rho}=\det[\rme^{tx_iy_j}]$ vanishes to
the third order at $t=0$, the power sums of the even and odd action
differences agree up to the second order; then, $P-Q$ is a constant, which
is $-Q(0)$ because $P(0)=0$.
In the variable $z=P/(P-Q)$, which is nothing but $z(\zeta)$ in
Eq.~\eqref{eq:N3}, we obtain $zE_z=-kO$ and $(1-z)O_z=kE$, so that
$f=E+O$ satisfies $[z(1-z)f_z]_z=k(1-k)f$ with $f(0)=1$.
\end{proof}
We also confirmed Eq.~\eqref{eq:N3} as an identity of rational Taylor
coefficients for several spectra and values of~$k$.

Let us consider $x=(0,2,3)$, $y=(0,3,4)$, and $\sigma=\mathrm{id}$.
The action differences are $1$, $6$, and~$12$ for the transpositions, and
$9$ and~$10$ for the three-cycles; Eq.~\eqref{eq:N3} gives
$z=\zeta(\zeta-9)(\zeta-10)/72$.
We write $F(z)={}_2F_1(k,1-k;1;z)$ and $G(z)=F(1-z)$.
The logarithmic part of~$F$ at $z=1$ is $-(\sin\pi k/\pi)G(z)\log(1-z)$,
and that of~$G$ at $z=0$ is $-(\sin\pi k/\pi)F(z)\log z$~\cite{DLMF}.
Along~$\gamma_+$, the image of the path encircles $z=1$ once, through
$\zeta=1$ and~$6$, and then $z=0$ once, through $\zeta=9$ and~$10$; the
scalar germ becomes $F+sG$ and then $(1+s^2)F+sG$, with
$s=2\rmi\sin\pi k$.
Reading off the coefficients at the five points, we obtain
\begin{equation}
  \Stokes^{+}_{\rho\,\mathrm{id}}=s,\ s,\ s^2,\ s^2,\ s+s^3
  \qquad
  \text{at $A^{(\mathrm{id})}_\rho=1$, $6$, $9$, $10$, and~$12$},
  \label{eq:lateralN3}
\end{equation}
and the lower continuation~$\gamma_-$ gives the opposite sign at the
three-cycles.
We also integrated Eq.~\eqref{eq:okubo} numerically along~$\gamma_+$; the
results in Table~\ref{tab:lateral} agree with Eq.~\eqref{eq:lateralN3}.
Note that, at $k=1/6$ and~$5/6$, $s+s^3=0$: the farthest transposition
gives no singularity on this path, while the two nearer ones remain.
Thus, the coefficient of a saddle at a given point depends on the path, and
the transpositions are distinguished only for the first singularities.

\begin{table}[t]
  \centering
  \caption{Upper lateral Stokes constants $\Stokes^{+}_{\rho\,\mathrm{id}}$
  for $N=3$, $x=(0,2,3)$, and $y=(0,3,4)$, obtained by numerical
  integration of Eq.~\eqref{eq:okubo}, compared with
  Eq.~\eqref{eq:lateralN3} in terms of $s=2\rmi\sin\pi k$.}
  \label{tab:lateral}
  \begin{tabular}{ccccccc}
    \toprule
    $A^{(\mathrm{id})}_\rho$ & $\rho$ & $k=1/2$ & $k=1/3$ & $k=0.3$ & $k=1/6$ & Eq.~\eqref{eq:lateralN3}\\
    \midrule
    $1$ & transposition & $2\rmi$ & $1.732051\rmi$ & $1.618034\rmi$ & $\rmi$ & $s$\\
    $6$ & transposition & $2\rmi$ & $1.732051\rmi$ & $1.618034\rmi$ & $\rmi$ & $s$\\
    $9$ & three-cycle & $-4$ & $-3$ & $-2.618034$ & $-1$ & $s^2$\\
    $10$ & three-cycle & $-4$ & $-3$ & $-2.618034$ & $-1$ & $s^2$\\
    $12$ & transposition & $-6\rmi$ & $-3.464102\rmi$ & $-2.618034\rmi$ & $0$ & $s+s^3$\\
    \bottomrule
  \end{tabular}
\end{table}

\section{Cheshire cat at integer \texorpdfstring{$k$}{k}}
\label{sec:cheshire}

At a positive integer~$p$, the per-saddle series terminate and
$\Stokes_p=0$: no trace of the other saddles is left in the perturbative
data.
Following the idea of the Cheshire cat resurgence~\cite{Kozcaz:2016wvy}, we
deform the multiplicity as $k=p+\epsilon$.
Since $h^{(\sigma)}_n$ is a polynomial in~$k$, we have
$h^{(\sigma)}_n=h^{(\sigma)}_n|_p+\epsilon\,\partial_kh^{(\sigma)}_n|_p+O(\epsilon^2)$.
Since $\Stokes_k/(2\pi\rmi)=\sin\pi k/\pi=(-1)^p\epsilon+O(\epsilon^3)$,
the other saddles are expected to appear in the first variation.
In fact, we prove the following without assuming
Conjecture~\ref{conj:stokes}:
\begin{theorem}
\label{thm:cheshire}
Let $p$ be a positive integer.
Then, $h^{(\sigma)}_n|_{k=p}=0$ for $n>pM$, and
\begin{equation}
  \partial_kh^{(\sigma)}_n\Big|_{k=p}
  =(-1)^p\sum_{\tau\in\calT}\sum_{m=0}^{pM}
  \frac{(n-m-1)!}{\bigl(S_\sigma-S_{\sigma\tau}\bigr)^{n-m}}\,
  h^{(\sigma\tau)}_m\Big|_{k=p},
  \qquad
  n>pM.
  \label{eq:cheshire}
\end{equation}
\end{theorem}
The proof is given in Appendix~\ref{app:proof}.
The key ingredients are the symmetries $k\mapsto-k$ and $k\mapsto1-k$ of
Eq.~\eqref{eq:okubo}, which imply that the coefficient in
Eq.~\eqref{eq:local} satisfies
\begin{equation}
  c^{\gamma}_{\rho\sigma}(k+1)=\sgn(\sigma^{-1}\rho)\,c^{\gamma}_{\rho\sigma}(k)
  \label{eq:shift}
\end{equation}
on any fixed path~$\gamma$.
Since $c^{\gamma}_{\rho\sigma}(0)=0$ and
$\partial_kc^{\gamma}_{\rho\sigma}(0)=-T_{\rho\sigma}$, all the logarithms
vanish at integer~$k$, and their first variation is purely
transpositional, even though the lateral data at generic~$k$ are not
(Sect.~\ref{sec:lateral}).
For the example of Table~\ref{tab:lateral}, we also find numerically that
$\Stokes^+$ at $k=1.3$ agrees with that at $k=0.3$ up to the sign
$\sgn(\sigma^{-1}\rho)$, as Eq.~\eqref{eq:shift} requires.
Independently of the proof, we confirmed Eq.~\eqref{eq:cheshire} as an
identity of rational numbers for every component, with $N=3$ and $p=1$,
$2$, and~$3$, and with $N=4$ and $p=1$ and~$2$, up to $n=30$.

For the scalar series $f^{(\sigma)}_n=\one^{\mathsf{T}}h^{(\sigma)}_n$, which
gives the expansion of~$J_k$, the result can be sharpened:
\begin{corollary}
\label{cor:scalar}
Equation~\eqref{eq:cheshire} with $h$ replaced by~$f$ holds for
$n>(p-1)M$, with the upper limit of the sum over~$m$ replaced by $(p-1)M$.
\end{corollary}
This follows from the reflection $f^{(\sigma)}_n(k)=f^{(\sigma)}_n(1-k)$
(Lemma~\ref{lem:reflection}), with Theorem~\ref{thm:cheshire} at $p-1$ for
$p\geq2$ and with the first variation at $k=0$ for $p=1$; we also confirmed
it as rational identities for $N=3$ and~$4$.
In particular, at $p=1$ we have
$\partial_kf^{(\sigma)}_n|_{k=1}=-(n-1)!\sum_{\tau\in\calT}(A^{(\sigma)}_{\sigma\tau})^{-n}$
for all $n\geq1$.

Equation~\eqref{eq:cheshire} states that the $O(\epsilon)$ part of the Borel
transform has logarithmic singularities at
$\zeta=S_\sigma-S_{\sigma\tau}$, whose discontinuities are the (finite)
series of the adjacent saddles at~$p$.
For the unitary case $p=1$, this means that the one-loop exactness of the
HCIZ integral~\eqref{eq:HCIZ} is the integer-$k$ shadow of the resurgent
transseries, which is fully present at the orthogonal point $k=1/2$; the
symplectic case $p=2$ behaves in the same way.
The non-adjacent saddles appear at higher orders in~$\epsilon$; for the
three-cycle in Sect.~\ref{sec:lateral}, Eq.~\eqref{eq:shift} gives
$c^{+}_{\rho\,\mathrm{id}}(p+\epsilon)=-2\pi\rmi\epsilon^2+O(\epsilon^4)$ at
every integer~$p$.

\section{Conclusion}
\label{sec:conclusion}

In this paper, we studied the saddle-point expansion of the
$\beta$-deformed HCIZ integrals on the basis of the type-$A$ Dunkl kernel.
We derived the differential equation~\eqref{eq:ode} for the vector of
non-symmetric kernels and the Okubo-type system~\eqref{eq:okubo} in the
Borel plane.
Then, we conjectured that, for real spectra, the first Borel
singularities appear only at the saddles related by a transposition, with
the Stokes constant~\eqref{eq:mainresult}; this was proven for $N=2$ and
tested by the large-order behavior for $N=3$ and~$4$, and we have no
complete proof for general~$N$.\footnote{%
ChatGPT 6.3 Astra has proposed a proof of
Conjecture~\ref{conj:stokes} for arbitrary~$N$.
The argument has been examined by Gemini and by Claude,
the latter with exact and numerical tests for $N\leq5$, and no gap has
been found.
The author has not yet verified it and plans to incorporate it into a
larger project.}
Farther singularities, which are reached by lateral continuation, include
non-adjacent saddles with coefficients polynomial in $2\rmi\sin\pi k$; for
$N=3$, they follow from the hypergeometric representation~\eqref{eq:N3}.
At positive integer~$k$, we proved the termination of the series and the
exact identity~\eqref{eq:cheshire} for the first variation, in which only
the transpositions appear.

In the variable~$t$, Eq.~\eqref{eq:ode} is a confluent form of the Casimir
connection of~$S_N$ acting on its regular representation, whose Stokes
data are believed to be described by quantum groups and quantum Weyl
groups~\cite{Millson:2005,ToledanoLaredo:2002,Xu:2018ibc}.
Note that $2\rmi\sin\pi k=q^{1/2}-q^{-1/2}$ with $q=\rme^{2\pi\rmi k}$ is the
natural Hecke-algebra parameter.
The lateral data in Table~\ref{tab:lateral} suggest a combinatorial
structure on~$S_N$ behind the full Stokes matrices; a precise dictionary
with these results has not been identified so far, and this is a future
problem.

It is interesting to extend the present analysis to the correlators.
The non-symmetric kernel at $k=1$ gives all unitary Itzykson--Zuber
correlators~\cite{Drachov:2026bwq}, and our preliminary numerical study
at $N=3$ suggests that the signed and unnormalized orthogonal-group
integral
$N!\int_{\mathrm{O}(N)}\rmd O\,\sgn(\sigma)\prod_iO_{i\sigma(i)}(\det O)^{-1}
\rme^{\tr XOYO^{\mathsf{T}}}$, with the Haar measure of unit volume, gives
$K_{1/2}(x,\sigma y)$; note that the sign is needed for the sum over~$\sigma$
to reproduce $N!\,J_{1/2}$.
If this is the case, the Borel analysis in Sect.~\ref{sec:borel} applies to
the $\mathrm{O}(N)$ correlators.
Note, however, that Theorem~\ref{thm:cheshire} concerns positive integers,
and it does not by itself give the Stokes data at $k=1/2$.
It is also intriguing to fix the transseries parameters of $J_{1/2}$ from
the regular singularity at $t=0$, and to consider the large-$N$ limit, in
which only $M=O(N^2)$ of the $N!$ saddles are adjacent to a given saddle.
We hope that the present approach, when further developed, will be useful
to investigate group integrals without localization.

\ack
This work was partially supported by Japan Society for the Promotion of Science (JSPS) Grant-in-Aid for Scientific Research Grant Number JP25K17402.
O.M.\ acknowledges the RIKEN Special Postdoctoral Researcher Program and RIKEN FY2025 Incentive Research Projects.

The numerical code and a draft of this manuscript were prepared with the assistance of the
AI systems Claude (Anthropic), including its coding agent Claude Code, and ChatGPT (OpenAI);
Gemini (Google) was also used to examine the proof proposal mentioned in the conclusion.
The author checked all results and takes full responsibility for the content.

\appendix

\section{Proof of Theorem~\ref{thm:cheshire}}
\label{app:proof}

We fix the source saddle~$\sigma$ and write $A_\rho=A^{(\sigma)}_\rho$.
The Borel transforms and their continuations along a fixed path are
holomorphic in~$k$, which follows from the convergent recursion near the
origin and the analytic dependence of Eq.~\eqref{eq:okubo} at ordinary
points.

\begin{lemma}
\label{lem:parity}
Let $D=\diag(\sgn\rho)$.
Then, $\widehat{H}^{(\sigma)}(\zeta;-k)=\sgn(\sigma)\,D\,\widehat{H}^{(\sigma)}(\zeta;k)$.
\end{lemma}
\begin{proof}
Since a transposition changes the sign of a permutation, $DTD=-T$.
Multiplying Eq.~\eqref{eq:okubo} by~$D$, we see that
$D\widehat{H}^{(\sigma)}(\zeta;k)$ solves Eq.~\eqref{eq:okubo} with $k$
replaced by~$-k$, with the initial value $\sgn(\sigma)e_\sigma$.
\end{proof}

\begin{lemma}
\label{lem:reflection}
The scalar series satisfy
$\one^{\mathsf{T}}h^{(\sigma)}_n(k)=\one^{\mathsf{T}}h^{(\sigma)}_n(1-k)$.
\end{lemma}
\begin{proof}
The formal column solves, in addition to Eq.~\eqref{eq:ode}, the equations
$\partial_{x_i}Y_\rho=ty_{\rho(i)}Y_\rho+k\sum_{j\neq i}Y_{\rho\tau_{ij}}/(x_i-x_j)$,
which commute with Eq.~\eqref{eq:ode}.
Applying $\sum_i\partial_{x_i}^2$ and summing over~$\rho$, the scalar
$F_\sigma=\rme^{-tS_\sigma}\one^{\mathsf{T}}\widehat{Y}^{(\sigma)}$ satisfies
\begin{equation}
  \Bigl(\nabla_x^2+2t\,\sigma y\cdot\nabla_x
  -2k(k-1)\sum_{i<j}\frac{1}{(x_i-x_j)^2}\Bigr)F_\sigma=0,
\end{equation}
which is invariant under $k\mapsto1-k$ (cf.\ Ref.~\cite{Hikami:2006wya}).
By Eq.~\eqref{eq:recursion}, the coefficient $f_n$ of $t^{-n}$ in~$F_\sigma$
is a rational function of~$x$, homogeneous of degree~$-n$, and regular at
$x=\sigma y$, where
$A^{(\sigma)}_\rho=|\sigma y-\rho y|^2/2>0$ for $\rho\neq\sigma$.
Suppose that $f_m(k)=f_m(1-k)$ for $m<n$.
Then, the coefficient of $t^{1-n}$ in the above equation shows that
$d_n=f_n(k)-f_n(1-k)$ satisfies $\sigma y\cdot\nabla_xd_n=0$, so that
$d_n(x)=d_n(x+r\sigma y)=r^{-n}d_n(\sigma y+x/r)\to0$ as $r\to\infty$.
Since $f_0=1$, the statement follows by induction.
\end{proof}

\begin{proposition}
\label{prop:shift}
On any fixed path~$\gamma$, Eq.~\eqref{eq:shift} holds.
\end{proposition}
\begin{proof}
By Lemma~\ref{lem:parity}, comparing the logarithmic terms in
Eq.~\eqref{eq:local}, we have
$c^{\gamma}_{\rho\sigma}(-k)=\sgn(\sigma^{-1}\rho)\,c^{\gamma}_{\rho\sigma}(k)$.
On the other hand, the scalar projection of Eq.~\eqref{eq:local} has the
logarithmic coefficient $c^{\gamma}_{\rho\sigma}(k)$, because
$\one^{\mathsf{T}}\widehat{H}^{(\rho)}(0)=1$; by Lemma~\ref{lem:reflection},
$c^{\gamma}_{\rho\sigma}(1-k)=c^{\gamma}_{\rho\sigma}(k)$.
Combining the two, we obtain
$c^{\gamma}_{\rho\sigma}(k+1)=c^{\gamma}_{\rho\sigma}(-k)
=\sgn(\sigma^{-1}\rho)\,c^{\gamma}_{\rho\sigma}(k)$.
\end{proof}

\begin{proof}[Proof of Theorem~\ref{thm:cheshire}]
At $k=0$, $\widehat{H}^{(\sigma)}=e_\sigma$, and differentiating
Eq.~\eqref{eq:okubo} with respect to~$k$ gives
$\partial_k\widehat{H}^{(\sigma)}_\rho|_{k=0}=-T_{\rho\sigma}\log(1-\zeta/A_\rho)$
for $\rho\neq\sigma$, while the $\sigma$-component vanishes.
Hence, $c^{\gamma}_{\rho\sigma}(0)=0$ and
$\partial_kc^{\gamma}_{\rho\sigma}(0)=-T_{\rho\sigma}$ on any path.
By Proposition~\ref{prop:shift}, we have
\begin{equation}
  c^{\gamma}_{\rho\sigma}(p)=0,
  \qquad
  \partial_kc^{\gamma}_{\rho\sigma}(p)=(-1)^{p+1}T_{\rho\sigma}.
  \label{eq:jet}
\end{equation}

First, at $k=p$, all the local logarithms vanish on every path, so that
$\widehat{H}^{(\sigma)}(\zeta;p)$ is entire.
Equation~\eqref{eq:okubo} reads $\widehat{H}'=-k\Lambda T\widehat{H}$
with $\Lambda=\diag\bigl((\zeta-A_\rho)^{-1}\bigr)$, whose coefficient is
$-kT/\zeta+O(|\zeta|^{-2})$ uniformly in the direction; since the real
symmetric matrix~$T$ has the norm~$M$, integration along rays gives
$|\widehat{H}^{(\sigma)}(\zeta;p)|=O(|\zeta|^{pM})$.
Thus, $\widehat{H}^{(\sigma)}(\zeta;p)$ is a polynomial of degree at
most~$pM$, which is the termination.

Then, let us consider
\begin{equation}
  G(\zeta)
  =\partial_k\widehat{H}^{(\sigma)}(\zeta;k)\Big|_{k=p}
  -(-1)^{p+1}\sum_{\tau\in\calT}
  \widehat{H}^{(\sigma\tau)}(\zeta-A_{\sigma\tau};p)
  \log\Bigl(1-\frac{\zeta}{A_{\sigma\tau}}\Bigr).
  \notag
\end{equation}
By Eqs.~\eqref{eq:local} and~\eqref{eq:jet}, all the logarithms cancel,
and $G$ is entire.
Since the shifted polynomials
$P_\tau(\zeta)=\widehat{H}^{(\sigma\tau)}(\zeta-A_{\sigma\tau};p)$ satisfy
the same equation as $P=\widehat{H}^{(\sigma)}(\zeta;p)$, differentiating
Eq.~\eqref{eq:okubo} with respect to~$k$ gives
\begin{equation}
  G'=-p\Lambda TG-\Lambda TP
  -(-1)^{p+1}\sum_{\tau\in\calT}\frac{P_\tau}{\zeta-A_{\sigma\tau}},
  \notag
\end{equation}
which contains no logarithm.
The source is $O(|\zeta|^{pM-1})$ uniformly in the direction, and
integration along rays gives $|G(\zeta)|=O(|\zeta|^{pM}\log|\zeta|)$; by
the Cauchy estimate, $G$ is a polynomial of degree at most~$pM$.
Finally, for $n>m$,
\begin{equation}
  n!\,[\zeta^n]\,\frac{(\zeta-A)^m}{m!}\log\Bigl(1-\frac{\zeta}{A}\Bigr)
  =-(n-m-1)!\,A^{m-n},
  \notag
\end{equation}
and Eq.~\eqref{eq:cheshire} follows for $n>pM$.
\end{proof}

\bibliographystyle{utphys}
\bibliography{ref,ref_om}

\providecommand{\href}[2]{#2}\begingroup\raggedright\begin{thebibliography}{10}

\bibitem{Harish-Chandra:1957dhy}
Harish-Chandra, ``{Differential Operators on a Semisimple Lie Algebra},'' \href{http://dx.doi.org/10.2307/2372387}{{\em Am. J. Math.} {\bfseries 79} no.~1, (1957) 87}.

\bibitem{Itzykson:1979fi}
C.~Itzykson and J.~B. Zuber, ``{The Planar Approximation. 2.},'' \href{http://dx.doi.org/10.1063/1.524438}{{\em J. Math. Phys.} {\bfseries 21} (1980) 411}.

\bibitem{Duistermaat:1982vw}
J.~J. Duistermaat and G.~J. Heckman, ``{On the Variation in the cohomology of the symplectic form of the reduced phase space},'' \href{http://dx.doi.org/10.1007/BF01399506}{{\em Invent. Math.} {\bfseries 69} (1982) 259--268}.

\bibitem{Ecalle:1981}
J.~Ecalle, {\em {Les Fonctions R{\'e}surgentes. Vol. 1--3}}.
\newblock Publ. Math. Orsay, 1981.

\bibitem{Dorigoni:2014hea}
D.~Dorigoni, ``{An Introduction to Resurgence, Trans-Series and Alien Calculus},'' \href{http://dx.doi.org/10.1016/j.aop.2019.167914}{{\em Annals Phys.} {\bfseries 409} (2019) 167914}, \href{http://arxiv.org/abs/1411.3585}{{\ttfamily arXiv:1411.3585 [hep-th]}}.

\bibitem{Aniceto:2018bis}
I.~Aniceto, G.~Basar, and R.~Schiappa, ``{A Primer on Resurgent Transseries and Their Asymptotics},'' \href{http://dx.doi.org/10.1016/j.physrep.2019.02.003}{{\em Phys. Rept.} {\bfseries 809} (2019) 1--135}, \href{http://arxiv.org/abs/1802.10441}{{\ttfamily arXiv:1802.10441 [hep-th]}}.

\bibitem{James:1964}
A.~T. James, ``{Distributions of Matrix Variates and Latent Roots Derived from Normal Samples},'' \href{http://dx.doi.org/10.1214/aoms/1177703550}{{\em Ann. Math. Stat.} {\bfseries 35} no.~2, (1964) 475--501}.

\bibitem{Muirhead:1982}
R.~J. Muirhead, \href{http://dx.doi.org/10.1002/9780470316559}{{\em {Aspects of Multivariate Statistical Theory}}}.
\newblock Wiley, 1982.

\bibitem{Dunkl:1989dvp}
C.~F. Dunkl, ``{Differential-difference operators associated to reflection groups},'' \href{http://dx.doi.org/10.1090/s0002-9947-1989-0951883-8}{{\em Trans. Am. Math. Soc.} {\bfseries 311} no.~1, (1989) 167--183}.

\bibitem{Dunkl:1991}
C.~F. Dunkl, ``{Integral Kernels with Reflection Group Invariance},'' \href{http://dx.doi.org/10.4153/CJM-1991-069-8}{{\em Can. J. Math.} {\bfseries 43} (1991) 1213--1227}.

\bibitem{Opdam:1993}
E.~M. Opdam, ``{Dunkl operators, Bessel functions and the discriminant of a finite Coxeter group},'' {\em Compos. Math.} {\bfseries 85} no.~3, (1993) 333--373.

\bibitem{deJeu:1993}
M.~F.~E. de~Jeu, ``{The Dunkl transform},'' \href{http://dx.doi.org/10.1007/BF01244305}{{\em Invent. Math.} {\bfseries 113} (1993) 147--162}.

\bibitem{Baker:1996kq}
T.~H. Baker and P.~J. Forrester, ``{The Calogero-Sutherland model and generalized classical polynomials},'' \href{http://dx.doi.org/10.1007/s002200050161}{{\em Commun. Math. Phys.} {\bfseries 188} (1997) 175--216}, \href{http://arxiv.org/abs/solv-int/9608004}{{\ttfamily arXiv:solv-int/9608004}}.

\bibitem{Rosler:2003}
M.~R{\"o}sler, ``{Dunkl Operators: Theory and Applications},'' \href{http://dx.doi.org/10.1007/3-540-44945-0_3}{{\em Lect. Notes Math.} {\bfseries 1817} (2003) 93--135}, \href{http://arxiv.org/abs/math/0210366}{{\ttfamily arXiv:math/0210366 [math.CA]}}.

\bibitem{Hikami:2006wya}
S.~Hikami and E.~Brezin, ``{WKB-Expansion of the HarishChandra-Itzykson-Zuber Integral for Arbitrary $\beta$},'' \href{http://dx.doi.org/10.1143/PTP.116.441}{{\em Prog. Theor. Phys.} {\bfseries 116} no.~3, (2006) 441--502}, \href{http://arxiv.org/abs/math-ph/0604041}{{\ttfamily arXiv:math-ph/0604041}}.

\bibitem{Drachov:2026bwq}
Y.~Drachov and A.~Morozov, ``{Itzykson-Zuber correlators: Ward identities and non-symmetric functions},'' \href{http://arxiv.org/abs/2612.16307}{{\ttfamily arXiv:2612.16307 [hep-th]}}.

\bibitem{Eynard:2005wg}
B.~Eynard and A.~P. Ferrer, ``{2-matrix versus complex matrix model, integrals over the unitary group as triangular integrals},'' \href{http://dx.doi.org/10.1007/s00220-006-1541-8}{{\em Commun. Math. Phys.} {\bfseries 264} (2006) 115--144}, \href{http://arxiv.org/abs/hep-th/0502041}{{\ttfamily arXiv:hep-th/0502041}}.

\bibitem{Bergere:2008da}
M.~Bergere and B.~Eynard, ``{Some properties of angular integrals},'' \href{http://dx.doi.org/10.1088/1751-8113/42/26/265201}{{\em J. Phys. A} {\bfseries 42} (2009) 265201}, \href{http://arxiv.org/abs/0805.4482}{{\ttfamily arXiv:0805.4482 [math-ph]}}.

\bibitem{Kozcaz:2016wvy}
C.~Koz{\c{c}}az, T.~Sulejmanpasic, Y.~Tanizaki, and M.~{\"U}nsal, ``{Cheshire Cat resurgence, Self-resurgence and Quasi-Exact Solvable Systems},'' \href{http://dx.doi.org/10.1007/s00220-018-3281-y}{{\em Commun. Math. Phys.} {\bfseries 364} no.~3, (2018) 835--878}, \href{http://arxiv.org/abs/1609.06198}{{\ttfamily arXiv:1609.06198 [hep-th]}}.

\bibitem{Ferrer:2006fd}
A.~P. Ferrer, B.~Eynard, P.~Di~Francesco, and J.~B. Zuber, ``{Correlation functions of Harish-Chandra integrals over the orthogonal and the symplectic groups},'' \href{http://dx.doi.org/10.1007/s10955-007-9350-9}{{\em J. Statist. Phys.} {\bfseries 129} (2007) 885--935}, \href{http://arxiv.org/abs/math-ph/0610049}{{\ttfamily arXiv:math-ph/0610049}}.

\bibitem{Chalykh:1990}
O.~A. Chalykh and A.~P. Veselov, ``{Commutative rings of partial differential operators and Lie algebras},'' \href{http://dx.doi.org/10.1007/BF02125702}{{\em Commun. Math. Phys.} {\bfseries 126} (1990) 597--611}.

\bibitem{DLMF}
``{NIST Digital Library of Mathematical Functions}.''. F. W. J. Olver et al. (eds.), Sec.~10.40 and Eq.~(15.8.10), \url{https://dlmf.nist.gov/}.

\bibitem{Millson:2005}
J.~J. Millson and V.~Toledano~Laredo, ``{Casimir Operators and Monodromy Representations of Generalised Braid Groups},'' \href{http://dx.doi.org/10.1007/s00031-005-1008-6}{{\em Transform. Groups} {\bfseries 10} (2005) 217--254}, \href{http://arxiv.org/abs/math/0305062}{{\ttfamily arXiv:math/0305062 [math.QA]}}.

\bibitem{ToledanoLaredo:2002}
V.~Toledano~Laredo, ``{A Kohno-Drinfeld theorem for quantum Weyl groups},'' \href{http://dx.doi.org/10.1215/S0012-9074-02-11232-0}{{\em Duke Math. J.} {\bfseries 112} no.~3, (2002) 421--451}.

\bibitem{Xu:2018ibc}
X.~Xu, ``{Stokes Phenomenon and Yang{\textendash}Baxter Equations},'' \href{http://dx.doi.org/10.1007/s00220-019-03565-7}{{\em Commun. Math. Phys.} {\bfseries 377} no.~1, (2020) 149--159}, \href{http://arxiv.org/abs/1808.07654}{{\ttfamily arXiv:1808.07654 [math-ph]}}.

\end{thebibliography}\endgroup
\end{document}